\documentclass[onecolumn,aps,prd,amsmath,amssymb,12pt]{revtex4-2}
\usepackage{graphicx}
\usepackage{booktabs}
\usepackage{bm}
\usepackage{hyperref}
\usepackage{mathrsfs}
\usepackage{xcolor}

\newtheorem{lemma}{Lemma}
\newtheorem{proposition}{Proposition}
\newtheorem{theorem}{Theorem}
\newtheorem{corollary}{Corollary}

\newtheorem{remark}{Remark}
\newenvironment{proof}{\par\noindent\textit{Proof.}\ }{\hfill$\square$\par\medskip}

\newcommand{\gbtz}{g_{\rm BTZ}}
\newcommand{\gt}{\tilde g}
\newcommand{\Lie}{\mathcal L}
\newcommand{\Ric}{\mathrm{Ric}}
\newcommand{\Rt}{\tilde R}
\newcommand{\Mext}{\mathcal M_{\rm ext}}
\newcommand{\Hodge}{\star}

\begin{document}

\title{A class of conformal representatives on the 3-dimensional BTZ exterior from conformal Killing-Yano geometry}

\author{Abbas M. Sherif}
\affiliation{Institute of Mathematics, Henan Academy of Sciences, Zhengzhou, China}
\email{abbasmsherif25@gmail.com}
\date{\today}

\begin{abstract}
We determine all conformal representatives $\gt=\Psi^{-2}\gbtz$ on the 3-dimensional non-rotating BTZ exterior compatible with a conformal Killing--Yano Ricci soliton (CKY--RS) structure. In three dimensions conformal Killing--Yano 2-forms $Y$ are Hodge-dual to conformal Killing vectors. The conformal Killing vectors invariant under the angular identification form an $\mathfrak{sl}(2,\mathbb R)\oplus\mathfrak u(1)$ algebra generated by the Killing pair $\{\partial_t,\partial_\varphi\}$ and two conformal gradient fields $\nabla\psi_\pm$, with $\psi_\pm=\sqrt{r^2-r_h^2}\,e^{\pm\omega t}$, with their duals being non-closed Killing--Yano forms with vanishing soliton vector. The CKY--RS equations select a 3-parameter family $\Psi=c_0+A\psi_++B\psi_-$, with $c_0,A,B$, of constant conformal scalar curvature $\tilde{R}=-6(c_0^2+4r_h^2AB)/l^2$. The representative is locally flat, AdS or dS according to whether $c_0^2+4r_h^2AB$ is zero, positive or negative. When $Y$ has a non-vanishing $\partial_t$ component, a non-constant $\Psi$ requires $c_0=0$ and the representative is flat. Constant-time slices have constant mean curvature $k(\tau)=\gamma\tau-A\tau^{-1}$, with $\gamma=r_h^2B/l^2$, and constant negative Gauss curvature. Comparing the magnitude of the geodesic curvature $\hat{\kappa}(\tau)=\rho|\kappa(\tau)|$ of the curve with the normalized mean curvature $q=\rho|k|$ of the slice classifies the trapping structure completely, with $q<1$, $=1$, $>1$ corresponding to AdS, flat and dS type representative. Parameter choices producing representatives with a fully (anti-)trapped exterior are identified.
\end{abstract}

\maketitle


%%%%%%%%%%%%%%%%%%%%

\section{Introduction}\label{sec:intro}

%%%%%%%%%%%%%%%%%%%%

The BTZ black hole \cite{BTZ1992,BHTZ1993}, a quotient of anti-de~Sitter space by a discrete isometry \cite{Carlip1995}, is the simplest black hole model with a horizon, and associated thermodynamic properties. The metric is locally maximally symmetric and provides a rich setting for exact analysis of the interplay between local and global structures, a luxury not always available in higher dimensional spacetimes.

The interplay between local and global structures is enriched through two symmetry structures of spacetimes. One such symmetry structure is the \emph{conformal} structure. While the causal structure, null geodesics and null infinity carry conformally invariant properties, trapped surfaces, apparent horizons and the notion of an ``ideal boundary'' are generally not conformal invariant \cite{Penrose1965,Hayward1994,Faraoni2015}. Indeed, for a codimension 2 curve $S$ in an $n$-dimensional spacetime $(M,g)$ under the conformal map $g\to\gt:=\Omega^2 g$, the expansion of the future outgoing null normal $k^a$ transforms as 
\begin{align*}
\tilde\theta_{\tilde k}=\Omega^{-1} \bigl(\theta_k+(n-2)k^a\nabla_a\ln\Omega\bigr),
\end{align*} 
and so the trapping of $S$ depends on the conformal frame. Therefore, selecting a conformal frame has to be made on physical grounds, and having a \emph{geometric} way to select a conformal frame is desired. The second structure is the so-called hidden symmetry, Killing--Yano (KY) and conformal Killing--Yano (CKY) forms \cite{Yano1952,Kashiwada1968,KashiwadaTachibana1969,FKK2017}. These generalize Killing vectors and underlie the integrability structure of geodesic motion in many black hole spacetimes, including those of supergravity theories.

Conformal Killing--Yano Ricci solitons (CKY--RS) of \cite{HLS2026} by Habibivostakolaei, Lim, and the current author, had this as one of the tasks in mind: a natural way to select a conformal frame that is constrained by the background CKY geometry. In the CKY--RS framework, a conformal representative $\gt=\Psi^{-2}g$ together with the vector $\xi$ obtained as the divergence of a CKY 2-form must solve a conformal Ricci-soliton equation \cite{Fischer2004,Catino2016}. This selects frames by the symmetry of the background rather than an arbitrary choice. On the 3-dimensional non-rotating BTZ exterior, the CKY--RS structure generated by the 2-form and it divergence $Y=r\,dt\wedge dr$, $\xi=\partial_t$ yields a single time-dependent (branches through the exponent $\omega$), exactly flat representative, whose trapping and boundary geometries were completely worked out recently in \cite{Sherif2026}: the conformal representative is a boost quotient of a half Milne wedge, with totally umbilic hyperbolic slices, with the exterior that is entirely trapped (or anti-trapped), and boundary structure comprising of regular and singular points. The construction of the flat representative in \cite{HLS2026,Sherif2026} however did not address if it is in fact unique of a member of a class of representatives. Moreover, the uniqueness of the symmetric closed CKY 2-form was inferred from a spherically symmetric argument, whose validity is not justified when the ``sphere'' is a circle. 

In this paper, we address the gaps for the 3-dimensional non-rotating BTZ exterior, and then analyze the geometry of the resulting parametrized family of conformal representatives. Using the Hodge duality between CKY 2-forms and conformal Killing vectors (CKV) in three dimensions, we write down the complete algebra of CKY 2-forms by showing that the single-valued CKY 2-forms form a four-dimensional Lie algebra $\mathfrak{sl}(2,\mathbb R)\oplus\mathfrak u(1)$ of dual vectors. Two of these are closed (with one being the wedge product $r\,dr\wedge d\varphi$) while two are non-closed Killing--Yano forms $Y_\pm$ whose associated soliton vector vanishes. The CKY--RS equations become the rigidity statement that ``$\gt$ is Einstein'', plus a first-order condition on $\Psi$ along a Killing field. The solutions are $\Psi=c_0+A\psi_++B\psi_-$, a three-parameter family of metrics of constant curvature, with curvature $\Delta=(c_0^2+4r_h^2AB)/l^2$, i.e. $\Rt=-6\Delta$. The previously obtained flat frames of \cite{Sherif2026} are forced when the soliton vector has a non-zero $\partial_t$ component and $\Psi$ is non-constant (point (a) of Theorem \ref{thm:CKYRS}). An analysis of the trapping structure is carried out and the conditions for (anti-)trapping worked out: constant time slices are totally umbilic with mean curvature $k(\tau)=\gamma\tau-A\tau^{-1}$, and they have constant Gauss curvature. The trapping of any curve $S$ is completely determined by the geodesic curvature of $S$, $\hat{\kappa}(\tau)=\rho|\kappa(\tau)|$, and the normalized mean curvature $q=\rho|k|$ of the slice. The relative sign of $q$ to $1$ determines the conformal representative ``type'': $q<1$, $=1$, $>1$ for AdS, flat, dS type, providing a connection between the trapping geometry and the model conformal representative. On constant-$t$ slices, the horizon is at finite proper distance if and only if $c_0\neq0$. For $c_0=0$ it lies at infinite distance. This includes the flat representatives ($AB = 0$), as well as AdS ($AB > 0$) and dS ($AB < 0$) types. 

Locally, $\gbtz$ is AdS$_3$, hence conformally flat, and the Einstein metrics conformal to a space of constant curvature are classically known to carry quadratic conformal factors \cite{Brinkmann1925,YanoNagano1959,Kuhnel1988}. The local classification is therefore classical while the content here is global. On the quotient we prove that the periodic solutions form exactly the three-parameter family of metrics above, and that all other local solutions carry a non-periodic factor $e^{\pm r_h\varphi/l}$ (Proposition \ref{prop:Psi}). Moreover, we give the complete CKY structure with the decoupling of the soliton vector from the non-closed Killing--Yano forms (Propositions \ref{prop:alg}, \ref{prop:duals}, Theorem \ref{thm:CKYRS}). The trapping classification is likewise a global statement. It is important to point out that that on the branch with $\xi\propto\partial_\varphi$ the soliton equation does not carry much information beyond the Einstein condition (cf. Section \ref{sec:class}). 

Since the BTZ black hole is locally AdS$_3$, the family connects naturally to the Ads$_3$/CFT$_2$ correspondence: a single conformal factor captures time-dependent flat, AdS, and dS representatives., and the trapping structure is classified for each. Whether this admits a CFT interpretation is left open. The geometric classification is the result established here. What the classification here does settle is that the trapping of curves is not a property of the conformal class but of the representative -- the exterior can be made fully trapped -- and that trapping structure is tied to the character of singularities and boundary behavior. The connection to holography is therefore motivational: the representatives on which a CFT might be considered are now classified geometrically, together with their trapping and boundary structures.

The paper is organised as follows. Section \ref{sec:setting} fixes notation and introduces the CKY--RS structure. Section \ref{sec:CKY} determines the CKY forms and the associated soliton vector fields, determining the 4-dimensional Lie algebra of the CKVs. In Section \ref{sec:class}, we provide a complete classification of the representatives via the curvature and CKY--RS structures. In Section \ref{sec:geom}, we cast these geometries in the Milne form and characterize the local type and conformal infinity. A complete classification of the trapping structure is then provided for curves in umbilic constant $\tau$ slices with constant mean curvature and constant negative Gauss curvture. Implications for the sign of the mean curvature and the relationship between trapping geometry and representative ``type'' are discussed. Section \ref{sec:disc} discusses the results and open problems.

%%%%%%%%%%%%%%%%%%%%

\section{CKY--RS structure}\label{sec:setting}

%%%%%%%%%%%%%%%%%%%%

We briefly introduce the conformal Killing-Yano Ricci soliton (CKY--RS) structure, whose basic geometric structure and first examples were introduced in \cite{HLS2026}.\\

\noindent\textbf{CKY--RS structure.} The CKY--RS structure introduced in \cite{HLS2026} assigns to a \emph{conformal Ricci soliton} \cite{Catino2016} a soliton vector supplied by the background conformal Killing--Yano geometry. More precisely, Let $(M,g)$ be a manifold and let $\gt:=e^{2u}g$ be a metric conformal to $g$. The tuple $(M,g,u,\lambda)$ is a conformal Ricci soliton (CRS) if there exists a vector $\tilde\xi$ such that $\gt$ carries a Ricci soliton structure, i.e. $\widetilde\Ric:\equiv\Ric[\tilde g]$ satisfies \cite{Catino2016}
\begin{align*}
\widetilde\Ric+\frac12\Lie_{\tilde\xi}\gt=\lambda\gt,
\end{align*}
with $\lambda$ the soliton constant: the soliton is expanding, steady, or shrinking for $\lambda<0,\lambda=0,$ or $\lambda>0$.

The soliton vector $\xi$ is pure gauge and do not provide any useful constraints that would simplify the search for a conformal representative. On the other hand, there is a rich literature on conformal Killing-Yano geometry, through the conformal Killing-Yano (CKY) tensor, due to its relevance for the integrability structures of gravitational and supersymmetric metrics \cite{Kashiwada1968,KashiwadaTachibana1969,FKK2017}. Connecting the integrability of the background geometry to the solitonic structure was the primary drive behind the CKY--RS construction of \cite{HLS2026}. In this vein, the authors prescribed the divergence-free divergence of a CKY 2-form $Y$ on $g$ as the soliton vector: $\tilde\xi:=\xi[Y]$. That is, a \emph{conformal Killing-Yano Ricci} (CKY--RS) structure is the tuple
\begin{align*}
(M,g,u,\xi[Y],\lambda),
\end{align*}
such that there is a conformal metric $\gt:=e^{2u}g$ with $\gt$ a soliton whose soliton vector field is $\xi[Y]$. Notice, and this was particularly emphasizes in \cite{HLS2026}, that we are using the divergence of $Y$ from the background directly into the soliton equation, rather that the conformal $\tilde\xi[Y]$. This is precisely done to avoid the problem the $u$ is pure gauge, so that the background constrains $u$ which allows exact equations to solve for $u$.\\

\noindent\textbf{Locally flat BTZ representative and Milne form.} One of the very first examples of this structure was constructed on the 3-dimensional non-rotating BTZ metric is \cite{BTZ1992,BHTZ1993}
\begin{align}
\gbtz&=-f\,dt^2+f^{-1}dr^2+r^2d\varphi^2,\nonumber\\
f&=\frac{r^2-r_h^2}{l^2},\quad \varphi\sim\varphi+2\pi,\label{eq:btz}
\end{align}
with $r_h=l\sqrt m$ and $\Ric=-(2/l^2)\gbtz$, where $m$ the mass parameter.

In the \cite{HLS2026}, a CKY--RS structure \emph{selected} a pair of time-dependent flat representative on the exterior BTZ geometry. In particular, for the metric \eqref{eq:btz} the pair
\begin{align}
Y=r\,dt\wedge dr,\quad \xi[Y]=\partial_t\label{eq:cky-data}
\end{align}
is admissible. This is the circularly symmetric CCKY 2-form singled out by the product ansatz uniqueness argument of Proposition V.1 of \cite{HLS2026}. From the above CKY data, the full CKY--RS data was derived \cite{HLS2026}: Let 
\begin{align*}
M_{\rm ext}=\{(t,r,\varphi)\,|\,r>r_h,\ \varphi\sim\varphi+2\pi\}
\end{align*}
be the BTZ exterior. We orient $\Mext$ so that $\varepsilon_{tr\varphi}=\sqrt{|\det g|}=r$.  With $\psi=e^{-u}$,
\begin{align}
\tilde g&=\psi^{-2}g_{\rm btz},\quad \psi=\psi_0\sqrt{r^2-r_h^2}\,e^{\omega t},\nonumber\\
\omega&=\omega_\pm=\pm\frac{r_h}{l^2},\quad \psi_0>0.\label{gt}
\end{align}
Set $\varepsilon=\mathrm{sgn}\,\omega=\pm1$, so $\partial_t\ln\phi=\omega$ and the branch fixes contraction or expansion. The full CKY--RS data is then
\begin{align*}
(M,g_{\rm btz},-\ln\psi,\xi[Y],\lambda=-\omega),
\end{align*}
with $Y$ and $\xi$ given by \eqref{eq:cky-data}.\\

\noindent\emph{Milne frame.}
Following \cite{Sherif2026} we cast in the Milne frame for subsequent reference. Let us set
\begin{align}
r=r_h\coth\sigma,\quad \bar\varphi=\frac{r_h}{l}\varphi,\quad \tau=\frac{l}{r_h}e^{-\omega t}.\label{eq:milne}
\end{align}
Then,
\begin{align}
\gbtz&=\Bigl(\frac{l}{Z}\Bigr)^{\!2}\eta,\quad Z=\tau\sinh\sigma=\frac{l}{\psi_+},\nonumber\\
\eta&=-d\tau^2+\tau^2(d\sigma^2+\cosh^2\!\sigma\,d\bar\varphi^2),\label{eq:conf-flat}
\end{align}
where 
\begin{align*}
\eta&=-dT^2+dX^2+dZ^2,\quad T=\tau\cosh\sigma\cosh\bar\varphi,\\
X&=\tau\cosh\sigma\sinh\bar\varphi.
\end{align*} 
Thus $\Mext\cong W/\Gamma$ with 
\begin{align*}
W=\{T>0,\ T^2-X^2-Z^2>0,\ Z>0\},\quad \Gamma=\langle B_\Lambda\rangle,
\end{align*} 
where $\Gamma$ is the boost of 
\begin{align*}
\Lambda=2\pi \frac{r_h}{l}
\end{align*} 
in the $(T,X)$ plane. The future direction is of decreasing $\tau$.

Without loss of generality, we set $\psi_0=1$. Then, the following functions are to play a central role in what are to follow:
\begin{align}
\psi_\pm&=\sqrt{r^2-r_h^2}\,e^{\pm\omega t},\quad \psi_+\psi_-=r^2-r_h^2,\nonumber\\
\frac{\psi_-}{\psi_+}&=e^{-2\omega t}=\frac{r_h^2}{l^2}\tau^2,\label{eq:psipm}
\end{align}
the conformal factors derived form the CKY--RS in \cite{HLS2026} for the flat representatives.

This purpose of this work is to extend \cite{Sherif2026} by deriving the complete set of representatives.

%%%%%%%%%%%%%%%%%%%%

\section{Conformal Killing--Yano forms on the BTZ exterior}\label{sec:CKY}

%%%%%%%%%%%%%%%%%%%%

In this section we derive the CKY data on $\Mext$, providing the general solution $\Psi=e^{-u}$, the conformal factor, resulting from the Obata-type Hessian equation on Einstein backgrounds (the Obata-type equation was analyzed in \cite{HLS2026}). Throughout, we consider $\Psi\neq0$ on the region considered.

\begin{lemma}[Hodge duality]\label{lem:hodge}
On an oriented three-dimensional Lorentzian manifold let $Y_{bc}=\varepsilon_{abc}V^a$. Then $V$ is a conformal Killing vector (CKV) iff $Y$ is a CKY 2-form. Let $\theta=\nabla\!\cdot\!V$ be the divergence of $V$, and write
\begin{align*}
\nabla_aV_b=\varepsilon_{abc}\xi^c+\frac{1}{3}\theta g_{ab}.
\end{align*}
Then,
\begin{equation}
\nabla_aY_{bc}=g_{ab}\xi_c-g_{ac}\xi_b+\frac{1}{3}\theta\varepsilon_{abc},\quad dY=\theta\,\varepsilon,
\label{eq:CKYstruct}
\end{equation}
and $(1/2)\nabla^aY_{ac}=\xi_c$. In particular $Y$ is closed iff $V$ is divergence-free.
\end{lemma}

\begin{proof}
($\Rightarrow$) Let $V$ is a CKV. Then, 
\begin{align*}
\nabla_aV_b=A_{ab}+\frac13\theta g_{ab},
\end{align*} 
with $A$ antisymmetric, and so $A_{ab} =\varepsilon_{abc}\xi^c$ for a unique $\xi$. It follows that
\begin{align*}
\nabla_aY_{bc}=\varepsilon_{dbc}\nabla_aV^d=\varepsilon_{dbc}\varepsilon_a{}^d{}_e\xi^e+\frac13\theta\varepsilon_{abc}.
\end{align*}
Using the identity $\varepsilon_{dbc}\varepsilon^{d}{}_{ea}=-(g_{be}g_{ca}-g_{ba}g_{ce})$ gives \eqref{eq:CKYstruct}.

($\Leftarrow$) Suppose $Y$ satisfies \eqref{eq:CKYstruct} for some $\xi$ and $\theta$. Since $\varepsilon^{abc}\varepsilon_{dbc}=-2\delta^a_d$, one has 
\begin{align*}
V^d=-\tfrac12\varepsilon^{dbc}Y_{bc}.
\end{align*} 
Contracting \eqref{eq:CKYstruct} with $-(1/2)\varepsilon_d{}^{bc}$ gives 
\begin{align*}
\nabla_aV_d=\varepsilon_{adc}\xi^c+\frac13\theta g_{ad}.
\end{align*} 
That is, $V$ is a CKV. Finally, contracting \eqref{eq:CKYstruct} gives $\nabla^aY_{ac}=3\xi_c-\xi_c=2\xi_c$, while the totally antisymmetric part is precisely $dY=\theta\varepsilon$.
\end{proof}

Lemma \ref{lem:hodge} shows that a CKY 2-form can be non-closed while its soliton vector $\xi$ vanishes, a possibility not explicitly considered in \cite{HLS2026}.

\subsection{Single-valued solutions}

\begin{proposition}\label{prop:Psi}
The $\varphi$-periodic solutions of the Obata-type Hessian equation 
\begin{align*}
\nabla_a\nabla_b\Psi=\frac{\Psi_h}{l^2} g_{ab},
\end{align*} 
on $\Mext$ are
\begin{align}
\Psi&=c_0+A\psi_++B\psi_-,\nonumber\\
&=c_0+\sqrt{r^2-r_h^2}\bigl(Ae^{\omega t}+Be^{-\omega t}\bigr),\quad c_0,A,B\in\mathbb R.\label{eq:Psisol}
\end{align}
\end{proposition}

\begin{proof}
The non-zero Christoffel symbols of \eqref{eq:btz} are 
\begin{align*}
\Gamma^t_{tr}&=\frac{1}{2}\frac{f'}{f}=-\Gamma^r_{rr}=f^2\Gamma^r_{tt},\\
\quad \Gamma^r_{\varphi\varphi}&=-rf, \quad\Gamma^\varphi_{r\varphi}=\frac{1}{r}. 
\end{align*}
We fourier expand $\Psi$:
\begin{align*}
\Psi=\sum_m\Psi_m(t,r)e^{im\varphi}.
\end{align*} 
The $(t\varphi)$ and $(r\varphi)$ components give the set of equations
\begin{align*} 
im\,\partial_t\Psi_m&=0,\\
im\left(\Psi_m'-\frac{\Psi_m}{r}\right)&=0.
\end{align*} 
Therefore, for $m\neq0$, $\Psi_m=C_mr$. The $(\varphi\varphi)$ component then gives 
\begin{align*}
C_mr\left(m^2+\frac{r_h^2}{l^2}\right)=0, 
\end{align*}
hence $C_m=0$. Absent periodicity, the same computation admits $r\,e^{\pm r_h\varphi/l}$. It then follows that $\Psi=\Psi(t,r)$. The $(\varphi\varphi)$ equation reads 
\begin{align*}
rf\Psi_{,r}=\left(\frac{r^2}{l^2}\right)(\Psi-c_0)\implies\Psi_{,r}=\frac{(\Psi-c_0)}{(r^2-r_h^2)}r,
\end{align*}
from which it follows 
\begin{align*}
\Psi=c_0+p(t)\sqrt{r^2-r_h^2}. 
\end{align*}
The $(tr)$ and $(rr)$ equations are then identities, and the $(tt)$ equation reduces to 
\begin{align*}
\ddot p=\omega^2p,
\end{align*} 
which has the solution of the parenthesis in \eqref{eq:Psisol}.
\end{proof}

\begin{proposition}[Single-valued CKVs]\label{prop:alg}
The Lie algebra of CKVs of $\Mext$ invariant under $\Gamma$ is four-dimensional, spanned by the Killing fields $\partial_t,\partial_\varphi$ and the closed conformal gradient vector fields $V_\pm=\nabla\psi_\pm$,
\begin{align}
\nabla_a\nabla_b\psi_\pm&=\frac{\psi_\pm}{l^2}g_{ab},\\
V_\pm&=e^{\pm\omega t}\left[\mp\frac{r_h}{\sqrt{r^2-r_h^2}}\,\partial_t+\frac{r\sqrt{r^2-r_h^2}}{l^2}\,\partial_r\right].
\label{eq:Vpm}
\end{align}
The commutators of the fields are
\begin{align*}
[\partial_t,V_\pm]=\pm\omega V_\pm,\quad [V_+,V_-]=-2\omega\,\partial_t,
\end{align*} 
and commute with $\partial_\varphi$, i.e. the algebra is $\mathfrak{sl}(2,\mathbb R)\oplus\mathfrak u(1)$. In the flat frame \eqref{eq:conf-flat}, $\partial_\varphi$ is the boost
\begin{align*}
X\partial_T+T\partial_X.
\end{align*} 
The field $\partial_t\propto$ the dilation, and $V_\pm$ are proportional to the translation $\partial_Z$ and the special
conformal generator along $Z$.
\end{proposition}

\begin{proof}
Let $W$ be the universal cover of $M_{\rm ext}$, and let $s=\sqrt{r^2-r_h^2}$. Set 
\begin{align*}
T_1&=\frac{lr}{r_h}\cosh\left(\frac{r_h\varphi}{l}\right),\quad X_1=\frac{lr}{r_h}\sinh\left(\frac{r_h\varphi}{l}\right),\\
T_2&=\frac{ls}{r_h}\sinh\omega t, \quad X_2=\frac{ls}{r_h}\cosh\omega t.
\end{align*} 
Then $\gbtz$ is induced from 
\begin{align*}
-T_1^2-T_2^2+X_1^2+X_2^2=-l^2,
\end{align*} 
in $\mathbb R^{2,2}$, and 
\begin{align*}
\psi_\pm=\frac{r_h}{l}(X_2\pm T_2).
\end{align*} 
The identification $\varphi\to\varphi+2\pi$ is the boost $B_\Lambda$, with $\Lambda=2\pi r_h/l\neq0$, in the $(1,1)$-plane $P=\mathrm{span}(T_1,X_1)$, which acts trivially on $P^\perp=\mathrm{span}(T_2,X_2)$.

Since $\gbtz$ is locally AdS$_3$, it is conformally flat, so its CKVs on $W$ forms a 10-dimensional space. They are six Killing vectors ($\theta=0$) $\mathcal K\cong\Lambda^2\mathbb R^{2,2}$, and four closed conformal gradient fields $\mathcal G=\{\nabla(N\!\cdot\!X):N\in\mathbb R^{2,2}\}$, with
\begin{align*}
\nabla^2(N\!\cdot\!X)=\frac{(N\!\cdot\!X)}{l^2}g,
\end{align*} 
for which 
\begin{align*}
\theta=\frac{3}{l^2}(N\!\cdot\!X)\not\equiv0,\quad N\neq0.
\end{align*} 
A vector field descends to $\mathcal{M}_{\rm ext}$ iff it is invariant under the identifying isometry $B_\Lambda$, it preserves $\mathcal K$ and $\mathcal G$, i.e. the invariants are $\mathcal K^{B}\oplus\mathcal G^{B}$. For the Killing piece, 
\begin{align*}
\mathcal K^{B}=\Lambda^2P\oplus\Lambda^2P^\perp=\mathrm{span}(\partial_\varphi,\partial_t).
\end{align*} 
The gradient fields are invariant iff $N$ is also invariant. A boost with $\Lambda\neq0$ has no fixed vector in $P$, so the fixed space is the orthogonal piece, whose embedding functions are $\psi_\pm$, i.e. the excluded functions $r e^{\pm r_h\varphi/l}\propto T_1\pm X_1$ are not $2\varphi$-periodic. Hence, the CKVs are 
\begin{align*}
\partial_t,\partial_\varphi,V_\pm=\nabla\psi_\pm,
\end{align*} 
a four-dimensional space. The forms \eqref{eq:Vpm} follow by raising an index, $V^t=-\psi_t/f$, $V^r=f\psi_r$, and the relations $[\partial_t,V_\pm]=\pm\omega V_\pm$, $[V_+,V_-]=-2\omega\partial_t$, $[\partial_\varphi,\cdot\,]=0$ follow by direct computations.
\end{proof}

\begin{proposition}[Duals and soliton vectors]\label{prop:duals}
Let $Y_1=\Hodge\partial_\varphi=r\,dt\wedge dr$, $Y_2=\Hodge\partial_t=r\,dr\wedge d\varphi$ and $Y_\pm=\Hodge V_\pm$. These four are CKY 2-forms, with
\begin{center}
\begin{tabular}{lcccc}
\toprule
 & \quad$Y_1$ & \quad$Y_2$ & \quad$Y_\pm$ \\ \midrule
$\xi[Y]$ & \quad$\partial_t$ & \quad$\partial_\varphi/l^2$ & \quad$0$\\
$dY$ & \quad$0$ & \quad$0$ & \quad$\dfrac{3\psi_\pm}{l^2}\,r\,dt\wedge dr\wedge d\varphi$. \\ \bottomrule
\end{tabular}
\end{center}
Hence, the general CKY 2-form is 
\begin{align*}
Y=c_1Y_1+c_2Y_2+d_+Y_++d_-Y_-,
\end{align*} 
with $\xi[Y]=c_1\partial_t+(c_2/l^2)\partial_\varphi$, which is Killing for $g$.
\end{proposition}

\begin{proof}
Follows from Lemma \ref{lem:hodge}. For $V=\partial_t$, the antisymmetrization $\nabla_{[a}V_{b]}=-(1/2)f'\,dr\wedge dt$ gives 
\begin{align*}
\xi^\varphi=\frac{1}{2}\frac{f'}{r}=\frac{1}{l^2}.
\end{align*} 
And for $V=\partial_\varphi$, $\nabla_{[a}V_{b]}=r\,dr\wedge d\varphi$ gives $\xi=\partial_t$. For $V_\pm$, 
\begin{align*}
\nabla_aV_b=(\psi_\pm/l^2)g_{ab}
\end{align*} 
is pure trace, and threfore $\xi=0$ and 
\begin{align*}
\theta=\frac{3}{l^2}\psi_\pm,
\end{align*}
thereby concluding the proof.
\end{proof}

Thus $Y_\pm$ are non-closed Killing--Yano 2-forms that do not change the soliton vector. The closed form $Y_2$ shows that the circularly symmetric closed CKY form of \cite{HLS2026} (also the reference \cite{Sherif2026}) is not unique on the BTZ exterior.

%%%%%%%%%%%%%%%%%%%%

\section{Classification of the conformal representatives}\label{sec:class}

%%%%%%%%%%%%%%%%%%%%

Here, we fully classify the conformal representatives via their curvature and CKY--RS structures.

\subsection{Reduction of the soliton system}

\begin{lemma}\label{lem:reduce}
Let $\xi$ be a Killing field of $g$ and $\gt=\Psi^{-2}g$. Then $\gt$ is a Ricci soliton with $\xi$ the soliton vector iff $\gt$ is Einstein, i.e. $\widetilde{\Ric}=c\,\gt$ with $c$ constant, and 
\begin{align*}
\xi(\Psi)=(c-\lambda)\Psi.
\end{align*}
\end{lemma}

\begin{proof}
We compute
\begin{align*}
\Lie_\xi\gt=-2\Psi^{-3}\xi(\Psi)g=-2\frac{\xi(\Psi)}{\Psi}\gt.
\end{align*} 
Thus, the soliton equation becomes 
\begin{align*}
\widetilde{\Ric}=\left(\lambda+\frac{\xi(\Psi)}{\Psi}\right)\gt. 
\end{align*}
By Schur's lemma the coefficient in the parenthesis is constant.
\end{proof}

\begin{lemma}[Einstein conformal factors]\label{lem:conc}
Let $\Ric=-(2/l^2)g$ in thdimension 3. Then $\gt=\Psi^{-2}g$ is Einstein iff 
\begin{align}
\nabla_a\nabla_b\Psi=\sigma g_{ab},\quad\sigma=\frac{1}{l^2}(\Psi-c_0),\quad c_0=\text{constant}.\label{eq:Hessian-sigma}
\end{align} 
With $\Psi_h:=\Psi-c_0$, we have the transformation law gives
\begin{equation}
\widetilde{\Ric}=\left(-\frac{2}{l^2}+\frac{4\Psi_h}{l^2\Psi}-\frac{2|\nabla\Psi|^2}{\Psi^2}\right)g.
\label{eq:Ricconf}
\end{equation}
\end{lemma}

\begin{proof}
For $\gt=\Psi^{-2}g$ in three dimensions,
\begin{align*}
\tilde{R}_{ab}=R_{ab}+\Psi^{-1}\nabla_a\nabla_b\Psi+(\Psi^{-1}\Box\Psi-2\Psi^{-2}|\nabla\Psi|^2])g_{ab}.
\end{align*} 
Then, $\gt$ is Einstein iff the trace-free part of  Hessian of $\Psi$ vanishes. Commuting derivatives in $\nabla_a\nabla_b\Psi=\sigma g_{ab}$ and contracting gives 
\begin{align*}
2\nabla_c\sigma=-R_{cd}\nabla^d\Psi=\frac{2}{l^2}\nabla_c\Psi,
\end{align*} 
and hence $\sigma$ is as in \eqref{eq:Hessian-sigma}, with 
\begin{align*}
\Box\Psi=\frac{3}{l^2}\Psi_h.
\end{align*} 
Inserting this into into the conformal Ricci expression gives \eqref{eq:Ricconf}.
\end{proof}

\subsection{Curvature and the CKY--RS structures}

\begin{proposition}\label{prop:curv}
Let $\Psi$ be as in \eqref{eq:Psisol},. Then,
\begin{align}\label{eq:curva}
|\nabla\Psi_h|^2=\frac{1}{l^2}(\Psi_h^2+4r_h^2AB),
\end{align} 
and $\gt=\Psi^{-2}\gbtz$ satisfies
\begin{align}
\widetilde{\Ric}=-2\Delta\,\gt,\quad R[\gt]=-6\Delta,\quad\Delta=\frac{c_0^2+4r_h^2AB}{l^2}. \label{eq:curv}
\end{align}
\end{proposition}

\begin{proof}
Using 
\begin{align*}
|\nabla\psi|^2=-f^{-1}(\partial_t\psi)^2+f(\partial_r\psi)^2,
\end{align*}
we have
\begin{align*}
|\nabla\psi_\pm|^2=\frac{1}{l^2}e^{\pm2\omega t}(r^2-r_h^2)=\frac{\psi_\pm^2}{l^2}.
\end{align*}
And using 
\begin{align*}
\partial_t\psi_+\partial_t\psi_-=-\omega^2(r^2-r_h^2)\quad \text{and} \quad \partial_r\psi_+\partial_r\psi_-=\frac{r^2}{r^2-r_h^2},
\end{align*}
we get
\begin{align*}
\nabla\psi_+\!\cdot\nabla\psi_-=\omega^2l^2+\frac{r^2}{l^2}=\frac{r_h^2+r^2}{l^2}=\frac{\psi_+\psi_-+2r_h^2}{l^2}.
\end{align*} 
With $\Psi_h=A\psi_++B\psi_-$,
\begin{align*}
|\nabla\Psi_h|^2&=\frac{A^2\psi_+^2+B^2\psi_-^2+2AB\,\psi_+\psi_-+4r_h^2AB}{l^2}\\
&=\frac{\Psi_h^2+4r_h^2AB}{l^2}.
\end{align*}
Since $\nabla\Psi=\nabla\Psi_h$, we have \eqref{eq:curva}. 

Now, multiplying \eqref{eq:Ricconf} by $\Psi^2$ and setting $\Psi=\Psi_h+c_0$ gives 
\begin{align*}
\frac{1}{l^2}(-2\Psi^2+4\Psi\Psi_h)-2|\nabla\Psi|^2=-\frac{2}{l^2}(c_0^2+4r_h^2AB)=-2\Delta.
\end{align*}
The $\gt$-trace of \eqref{eq:Ricconf} then gives the desired scalar curvature, thereby completing the proof.
\end{proof}

\begin{theorem}[CKY--RS structures]\label{thm:CKYRS}
Let 
\begin{align*}
Y=c_1Y_1+c_2Y_2+d_+Y_++d_-Y_-,
\end{align*} 
so that $\xi=c_1\partial_t+(c_2/l^2)\partial_\varphi$, and let $\Psi\neq0$ be single-valued.
\begin{enumerate}
\item[(a)] If $c_1\neq0$, a non-constant $\Psi$ gives a CKY--RS structure iff $c_0=0$ and either $\Psi=A\psi_+$ with $\lambda=-\omega c_1$, or $\Psi=B\psi_-$ with $\lambda=+\omega c_1$. In both cases the conformal curvature $\Delta=0$, which recovers the flat representatives of the references \cite{HLS2026,Sherif2026}. Constant $\Psi=c_0\neq0$ also satisfies the equations, with $\lambda=-2c_0^2/l^2$, a homethy which we regard as trivial.

\item[(b)] If $c_1=0$, every $\Psi$ in \eqref{eq:Psisol} gives a CKY--RS structure with $\lambda=c=-2\Delta$.
\end{enumerate}
\end{theorem}

\begin{proof}
By Lemma \ref{lem:reduce}, 
\begin{align*}
\xi(\Psi)=\kappa\Psi,\quad\kappa=c-\lambda,
\end{align*} 
and by Lemma~\ref{lem:conc} and Proposition \ref{prop:Psi}, $\Psi$ has the form \eqref{eq:Psisol}. Since $\partial_\varphi\Psi=0$, we have
\begin{align*}
\xi(\Psi)=c_1\omega(A\psi_+-B\psi_-),\quad\kappa\Psi=\kappa(c_0+A\psi_++B\psi_-).
\end{align*} 
The functions $1$ (the coefficient of $c_0$), $\psi_+$, $\psi_-$ are linearly independent, and therefore 
\begin{align*}
\kappa c_0&=0,\\
A(\omega c_1-\kappa)&=0,\\
B(\omega c_1+\kappa)&=0. 
\end{align*}
If $c_1\neq0$, the condition $\kappa=0$ forces $A=B=0$ (constant $\Psi$). For $\kappa\neq0$, this forces $c_0=0$ and, since $\omega c_1\neq-\omega c_1$, exactly one of $A,B$ non-zero: 
\begin{align*}
\kappa=\omega c_1,\ B=0\quad \text{or}\quad \kappa=-\omega c_1,\ A=0. 
\end{align*}
Then, 
\begin{align*}
\Delta=0,\quad c=0,\quad \lambda=-\kappa. 
\end{align*}
If $c_1=0$, $\xi(\Psi)=0$ which gives $\kappa\Psi=0$. Since $\Psi\not\equiv0$, $\kappa=0$. There are no additional constraints on $c_0,A$, and $B$ as every $(c_0,A,B)$ other than $(0,0,0)$) is allowed, with
\begin{align*}
\lambda=c=-2\Delta,
\end{align*}
which concludes the proof.
\end{proof}

%%%%%%%%%%%%%%%%%%%%

\section{Geometry of the representatives}\label{sec:geom}

%%%%%%%%%%%%%%%%%%%%

In this section we analyze the geometry of the representatives. We characterize the local type of the local metric geometry and conformal infinity. The trpping geometry of closed circles and general curves in the umbilic slices on $\Mext$ are fully characterized.

\subsection{Metric geometry}
We begin by casting the representatives in the Milne form.

\begin{proposition}[Flat-frame form]\label{prop:flat}
We introduce the functions
\begin{align*}
\Theta&=\frac{\Psi}{\psi_+}=a+\beta Z+\gamma\tau^2,\nonumber\\
a&=A,\quad\beta=\frac{c_0}{l},\quad\gamma=\frac{r_h^2}{l^2}B,\label{eq:Theta}
\end{align*}
so that the curvature function $\Delta$ takes the form
\begin{align*}
\Delta=\beta^2+4a\gamma
\end{align*}
Then, $\gt=\Theta^{-2}\eta$. In Milne coordinates
\begin{equation}
\gt=\frac{-d\tau^2+\tau^2(d\sigma^2+\cosh^2\!\sigma\,d\bar\varphi^2)}{\bigl(a+\beta\tau\sinh\sigma+\gamma\tau^2\bigr)^2}.
\label{eq:gtMilne}
\end{equation}
\end{proposition}

\begin{proof}
By \eqref{eq:conf-flat},
\begin{align*}
\gt=\Psi^{-2}\psi_+^2\eta.
\end{align*}
With $1/\psi_+=Z/l$ and \eqref{eq:psipm}, we find 
\begin{align*}
\frac{\Psi}{\psi_+}=c_0\frac{Z}{l}+a+B\frac{\psi_-}{\psi_+}=a+\beta Z+\gamma\tau^2.
\end{align*} 
Since $\tau^2=T^2-X^2-Z^2$ is the only combination involving the boost plane, the factor $\Theta$ is invariant under $\Gamma$.
\end{proof}

\begin{remark}[Moduli]\label{rem:moduli}
Time translation $t\to t+s$ is an isometry of $\gbtz$ and acts according to 
\begin{align*}
(A,B)\to(e^{\omega s}A,e^{-\omega s}B),
\end{align*} 
and $\Psi\to\lambda\Psi$ rescales $\gt\to\lambda^{-2}\gt$. Hence, up to isometry and homothety, the geometrically distinct members of the conformal representatives are labelled by the sign data of $(a,\gamma)$, the sign of $\beta$, and the ratio $\beta^2/|a\gamma|$ for $a\gamma\neq0$. The sign of $\Delta=\beta^2+4a\gamma$ fixes the local type.
\end{remark}

We work on the region $\mathcal{R}_+=\{\Theta>0\}\cap W$, i.e. $\{\Psi>0\}$) (the negative region $\Theta<0$ is covered under the reflection $(a,\beta,\gamma)\to-(a,\beta,\gamma)$).\\

\noindent\textbf{Local type.} By \eqref{eq:curv}, $\gt$ is locally AdS$_3$ of radius $L=\Delta^{-1/2}$ if $\Delta>0$, flat if $\Delta=0$, and dS$_3$ of radius $\ell=|\Delta|^{-1/2}$ if $\Delta<0$. We refer to these as the AdS, flat and dS types of representative.

For $a\neq0$, $(a,0,0)$ is the flat representative $a^{-2}\eta$ (branch $\omega_+$ of Theorem \ref{thm:CKYRS}). For $\gamma\neq0$, $(0,0,\gamma)$ is flat Milne representative with $\tau\to1/(\gamma\tau)$ (branch $\omega_-$ of Theorem \ref{thm:CKYRS}).
Representatives of the same type and $|\Delta|$ are locally isometric: each is an open region of the same model space $X_{\Delta}$ (AdS$_3$, $\mathbb{R}^{2,1}$, or dS$_3$) modulo a boost. They differ in the position of the boost axis relative to the region $\mathcal{U}\subset X_{\Delta}$ onto which the domain $\mathcal{R}_+$ is mapped.\\

\noindent\textbf{Conformal infinity.} For $\gamma\neq0$, with $Z_c=\beta/2\gamma$, one has
\begin{equation}
\Theta=\frac{\Delta}{4\gamma}+\gamma\bigl[T^2-X^2-(Z-Z_c)^2\bigr].
\label{eq:Theta2}
\end{equation}
Therefore, $\mathscr I=\{\Theta=0\}$ is the quadric surface $T^2-X^2-(Z-Z_c)^2=-\Delta/(4\gamma^2)$, a one-sheeted timelike hyperboloid for $\Delta>0$, a two-sheeted spacelike hyperboloid for $\Delta<0$, and a null cone for $\Delta=0$. For $\gamma=0$, $\mathscr I$ is the timelike plane $Z=-a/\beta$. 

\begin{remark}
The $c_1=0$ branch is the alternative $\Lie_\xi\Psi=0$ of \cite{HLS2026}. This is consistent with the periodic-orbit obstruction discussed there, since the orbits of $\partial_\varphi$ are closed. Here $\Lie_\xi\gt=0$, so the soliton is steady and the soliton equation carries no content beyond ``$\gt$ is Einstein''. The CKY structure supplies the compatibility of every Einstein scale with a Killing soliton field. For $c_2\neq0$, the soliton vector is non-zero, and for $c_1=c_2=0$ the soliton is trivial. This as a structural statement that simply requires emphasis and not an additional constraint.
\end{remark}

\subsection{Trapping geometry}
We now analyze the trapping of curves in the region $\mathcal{R}_+$.\\

\noindent\textbf{Slices, umbilicity and expansions.} Consider the slices 
\begin{align*}
\Sigma_\tau=\{\tau=\text{const}\}\cap\mathcal R_+
\end{align*} 
(these are the $t=$ const. slices in BTZ), with future unit timelike normal $u=-\Theta\,\partial_\tau$ and unit spacelike normal in the slice $n=-(\Theta/\tau)\partial_\sigma$ (direction of increasing $r$). Define
\begin{align}
k(\tau)&=\gamma\tau-\frac a\tau,\quad m(\tau)=\gamma\tau+\frac a\tau,\nonumber\\
\rho^{-2}&=\beta^2+m^2=\Delta+k^2,\nonumber\\
q&=\rho|k|=\frac{|k|}{\sqrt{\Delta+k^2}} .\label{eq:kmq}
\end{align}

\begin{lemma}[Umbilic slices]\label{lem:umb}
The slices $\Sigma_\tau$ are totally umbilic with constant mean curvature on each slice with second fundamental form 
\begin{align*}
K_{ab}=k(\tau)h_{ab},
\end{align*} 
where $k$ is the mean curvature, and with constant negative Gauss curvature 
\begin{align*}
K_\Sigma=-\rho^{-2}=-(\beta^2+m^2).
\end{align*}
\end{lemma}

\begin{proof}
The lapse on the slicing is $N=1/\Theta$. Since 
\begin{align*}
h=\Theta^{-2}\tau^2(d\sigma^2+\cosh^2\!\sigma\,d\bar\varphi^2),
\end{align*}
we have
\begin{align*}
K_{ab}=\frac12\Lie_uh_{ab}=-\frac{\Theta}{2}\partial_\tau h_{ab}=\Big(\partial_\tau\Theta-\frac{\Theta}{\tau}\Big)h_{ab}.
\end{align*} 
Using
\begin{align*}
\partial_\tau\Theta=\beta\sinh\sigma+2\gamma\tau,\quad\Theta=a+\tau\beta\sinh\sigma+\gamma\tau^2,
\end{align*} 
we obtain 
\begin{align*}
K_{ab}=\Big(\gamma\tau-\frac{a}{\tau}\Big)h_{ab}=k(\tau)h_{ab}.
\end{align*}
The Gauss equation for a spacelike hypersurface in a space of sectional curvature $-\Delta$ gives 
\begin{align*}
K_\Sigma=-\Delta-k^2=-(\beta^2+m^2),
\end{align*} 
where we have used $m^2-k^2=4a\gamma$.
\end{proof}

We note that umbilicity is conformally invariant, but the mean curvature now shifts.

Now, let $S\subset\Sigma_\tau$ be a curve, and fix null gauge
\begin{align*}
k^a=u^a+n^a,\quad \ell^a=\frac12(u^a-n^a).
\end{align*}
Then, the null expansions are 
\begin{equation}
\theta_{(k)}=k(\tau)+\kappa,\quad \theta_{(\ell)}=\frac12\bigl(k(\tau)-\kappa\bigr),
\label{eq:expansions}
\end{equation}
where $\kappa$ is the geodesic (mean) curvature of $S$ with respect to $n$ in $(\Sigma_\tau,h)$.

\begin{theorem}[Classification]\label{thm:class}
Define the geodesic curvature $\hat\kappa=\rho\kappa$ in units of the slice curvature radius $\rho$. On $\Sigma_\tau$ with $k(\tau)\neq0$, 
\begin{enumerate}
\item $S$ is future trapped if $k<0$ and $|\hat\kappa|<q(\tau)$ everywhere on $S$;

\item $S$ is future anti-trapped if $k>0$ and $|\hat\kappa|<q$;

\item $S$ is marginally trapped ($k<0$) or marginally anti-trapped ($k>0$) at a point where $|\hat\kappa|=q$; 

\item $S$ is untrapped where $|\hat\kappa|>q$; and 

\item On a slice with $k(\tau)=0$, no curve is trapped or anti-trapped. 
\end{enumerate}
Moreover,
\begin{equation}
q<1\ (\Delta>0),\quad q=1\ (\Delta=0),\quad q>1\ (\Delta<0).
\label{eq:qcrit}
\end{equation}
\end{theorem}

\begin{proof}
By \eqref{eq:expansions}, 
\begin{align*}
\theta_{(k)},\theta_{(\ell)}<0\quad&\text{iff}\quad k<\kappa<-k\quad  (k<0\text{ and }|\kappa|<|k|);\\
\theta_{(k)},\theta_{(\ell)}>0\quad&\text{iff}\quad -k<\kappa<k\quad  (k>0\text{ and }|\kappa|<|k|);\\
\theta_{(k)}\theta_{(\ell)}=&\frac12(k^2-\kappa^2)<0\quad\text{iff}\quad |\kappa|>|k|.
\end{align*} 
Multiplying through by $\rho$ gives the required trapping conditions. Finally, we have 
\begin{align*}
q^2=\frac{k^2}{(k^2+\Delta)},
\end{align*} 
which gives the curvature $\Delta$ relations relative to $q$.
\end{proof}

For $\beta=\gamma=0$ one recovers 
\begin{align*}
k=-\frac{a}{\tau},\quad\rho=\frac{\tau}{|a|},\quad q=1,
\end{align*} 
and the classification of \cite{Sherif2026}.\\

\noindent\textbf{Some implications.} We now comment on the implications for the sign of $k$ and when $S$ is an orbit of $\partial_{\bar\varphi}$.

\begin{corollary}[$k$ is signed]\label{cor:bounce}
With the future direction being of decreasing $\tau$, and with $\tau_*=\sqrt{a/\gamma}$ when $a\gamma>0$, a time-symmetric slice $k=0$ exists iff $a\gamma>0$. This forces $\Delta=\beta^2+4a\gamma>0$ (AdS type representative). For $\Delta<0$ one has $k^2>|\Delta|$ throughout $\mathcal R_+$, so $k$ never vanishes.
\end{corollary}
\begin{proof}
Since $k=\tau^{-1}(\gamma\tau^2-a)$, for $\Delta<0$ we have 
\begin{align*}
\rho^{-2}=\Delta+k^2=\beta^2+m^2\ge\beta^2,
\end{align*} 
and equality $\beta=m=0$ occurs only on $\Theta=0$ when $\beta=0$, which is excluded from $\mathcal R_+$. Hence $k^2>|\Delta|$.
\end{proof}
Table \ref{tab:localtype} classifies the local type of the representative geometries, and their trapping structures according to the signs of $a,\gamma$.

\begin{table*}[tbp]
\begin{center}
\begin{tabular}{@{}lll@{}}
\toprule
parameters & \qquad\qquad\qquad$\operatorname{sgn}k(\tau)$ & \qquad\qquad Evolution from past to future\\ \midrule
$a>0,\gamma>0$ & \qquad$+$ for $\tau>\tau_*$, $-$ for $\tau<\tau_*$ & \qquad anti-trapped $\to$ trapped (recollapse)\\
$a<0,\gamma<0$ & \qquad$-$ for $\tau>\tau_*$, $+$ for $\tau<\tau_*$ & \qquad trapped $\to$ anti-trapped (bounce)\\
$a\gamma<0,\ \gamma>0$ & \qquad$+$ always & \qquad anti-trapped throughout\\
$a\gamma<0,\ \gamma<0$ & \qquad$-$ always & \qquad trapped throughout\\
$\gamma=0$ & \qquad$-\operatorname{sgn}a$ & \qquad fixed\\
$a=0$ & \qquad$\operatorname{sgn}\gamma$ & \qquad fixed\\ \bottomrule
\end{tabular}
\caption{The entries give the type of trapping that can occur. For a given curve, one additionally requires $|\kappa|<|k|$.}
\label{tab:localtype}
\end{center}
\end{table*}

\begin{proposition}[Orbit circles]\label{prop:orbit}
The orbits of $\partial_{\bar\varphi}$, the circles
\begin{align*}
S_\sigma=\{\tau,\sigma=\text{const}\},
\end{align*}
have circumference $C=\Lambda\Theta^{-1}\tau\cosh\sigma$, with geodesic curvature 
\begin{align*}
\kappa=\beta\,\mathrm{sech}\,\sigma-m\tanh\sigma,
\end{align*} 
and are (anti-)trapped iff $Q(\sinh\sigma)<0$, where
\begin{align}
Q(s)=4a\gamma\,s^2-2\beta m\,s+\beta^2-k^2 .\label{eq:Q}
\end{align}
\end{proposition}

\begin{proof}
We compute
\begin{align*}
u(\ln C)&=-\frac{1}{\tau}\Theta+\partial_\tau\Theta=k,\\
n(\ln C)&=-\frac{1}{\tau}\Theta\partial_\sigma\ln\left(\frac{\cosh\sigma}{\Theta}\right)=\kappa,
\end{align*}
which reproduce \eqref{eq:expansions}. Then $|\kappa|<|k|$ is equivalent to 
\begin{align*}
(\beta-m\sinh\sigma)^2<k^2\cosh^2\sigma.
\end{align*}
That is, $Q<0$, where we have used $m^2-k^2=4a\gamma$.
\end{proof}

\vline 

\noindent(\emph{Closed-form subfamilies.}) We describe two closed-form subfamilies of the conformal representatives on $\Mext$.\\ 

\noindent\emph{FRW family with $\beta=0$.} In this case we have
\begin{align*}
\Theta=a+\gamma\tau^2, \quad  \text{and} \quad  \kappa=-m\tanh\sigma, 
\end{align*}
with 
\begin{align*}
\rho=1/|m|,\quad |\hat\kappa|=\tanh\sigma,
\end{align*}
for every orbit circle.
\begin{enumerate}
\item \emph{AdS type: $a,\gamma>0$.} If we set $L=1/(2\sqrt{a\gamma})$, with $T$ the proper time as measured from the $\tau=\infty$ end, we have the conformal local metric as
\begin{align*}
\gt=-dT^2+L^2\sin^2(T/L)\,(d\sigma^2+\cosh^2\!\sigma\,d\bar\varphi^2), 
\end{align*}
for $T\in(0,\pi L)$. This is AdS$_3$ in open slicing. Here, $q=|\cos(T/L)|$. Therefore, orbit circles are anti-trapped or trapped if and only if $\tanh\sigma<|\cos(T/L)|$. Outer circles ($\sigma\to\infty$) are untrapped, and the locus 
\begin{align*}
\tanh\sigma_*=|\cos(T/L)|
\end{align*} 
is an apparent horizon-like surface. At maximal expansion $T=\pi L/2$, there are no trapped circles.

\item \emph{dS type: $a\gamma<0$.} With $\ell=1/(2\sqrt{|a\gamma|})$ and, for 
\begin{align*}
\gamma>0>a,\quad \tau>\tau_0=\sqrt{|a|/\gamma},
\end{align*}
the local conformal metric is
\begin{align*}
\gt=-dT^2+\ell^2\sinh^2(T/\ell)\,(d\sigma^2+\cosh^2\!\sigma\,d\bar\varphi^2), 
\end{align*}
for $T=\ell\ln[(\tau+\tau_0)/(\tau-\tau_0)]\in(0,\infty)$. This is dS$_3$ in open slicing, with $q=\cosh(T/\ell)>1$. Every orbit circle is anti-trapped, and contractible circles of radius $R>\operatorname{arccoth}\cosh(T/\ell)$ are anti-trapped. For $\gamma<0<a$ the same statements hold with ``anti-trapped'' replaced by ``trapped'', now with $0<\tau<\tau_0=\sqrt{a/|\gamma|}$ and $T=l\ln[(\tau_0+\tau)/(\tau_0-\tau)]$.
\item \emph{Flat: $a=0$ or $\gamma=0$.} These are Milne universes with $k=\gamma\tau$ or $k=-a/\tau$, $q=1$.\\
\end{enumerate}

\noindent(\emph{Poincar\'e family with $\gamma=0$, $\beta>0$.}) This gives $\Theta=a+\beta Z$ and the local conformal metric takes the form
\begin{align*}
\gt=(\beta z)^{-2}(-dT^2+dX^2+dz^2),\quad z=Z+a/\beta.
\end{align*} 
This is the Poincar\'e AdS$_3$ of radius $1/\beta$, with
\begin{align*}
\Delta=\beta^2, \quad k=-\frac{a}{\tau},\quad q=\frac{|a|}{\sqrt{a^2+\beta^2\tau^2}}<1.
\end{align*} 
For $a<0$, the region is $z>0$, that is $Z>Z_0=|a|/\beta$, and slices are anti-trapped. Setting $x=Z_0/\tau$, $S_\sigma$ is anti-trapped if and only if $\sigma<\ln x$, whereas on the region $\mathcal R_+$ one requires $\sinh\sigma>x$. Since $\operatorname{arcsinh}x>\ln x$, every orbit circle satisfies $\sigma>\ln x$ and is therefore untrapped, although the slices themselves are anti-trapped. For $a>0$ the slices are trapped. Circles with $\sigma>\ln(\beta\tau/a)$ are trapped, and for $\tau<a/\beta$, all circles are trapped.

%%%%%%%%%%%%%%%%%%%%

\section{Discussion and open problems}\label{sec:disc}

%%%%%%%%%%%%%%%%%%%%

We have classified the conformal representatives of the 3-dimensional non-rotating BTZ exterior compatible with a CKY--RS structure of \cite{HLS2026}. The periodic solutions of the Obata-type Hessian equation form exactly the three-parameter family $\Psi = c_0 + A\psi_+ + B\psi_-$, for constants $c_0,A,B$ (Proposition \ref{prop:Psi}). The single-valued CKY 2-forms span the four-dimensional Lie algebra $\mathfrak{sl}(2,\mathbb{R}) \oplus\mathfrak{u}(1)$ of dual vectors, with the non-closed Killing--Yano forms $Y_\pm$ carrying vanishing soliton vector (Propositions \ref{prop:alg} and \ref{prop:duals}). The conformal scalar curvature, which is constant, is given by
\begin{align}
 \bar{R} = -6\left(c_0^2 + 4 r_h^2 A B\right)/l^2,
\end{align}
and parameter choices yield exactly one of a locally flat time-dependent, AdS, or dS representative. 

The trapping structure is manifestly richer than in the flat frame. The umbilic slices carry a mean curvature $k(\tau)=\gamma\tau-A\tau^{-1}$ which can have either sign, and the trapping geometry of curves in these slices are fully characterized. A complete classification is given by comparing $q=\rho|k|$ with the geodesic curvature $|\kappa|$ of the curve in the slice.

Two features of the family are worth emphasis. The first concerns the horizon. On constant-$t$ slices, the horizon is at finite proper distance if and only if $c_0\neq0$. For $c_0=0$ it lies at infinite distance. This includes the flat representatives ($AB = 0$), as well as AdS ($AB > 0$) and dS ($AB < 0$) types. The second concerns the trapping classification itself. The correspondence $q < 1$, $q = 1$, $q > 1$ for AdS, flat, and dS type is a diagnostic via trapping that depends on which representative one works with. This is use to demonstrate that trapped contractible curves exists in dS, and the Poincar\'{e}-type subfamily admits no trapped or anti-trapped orbit circles when $a<0$, but does admit trapped ones when $a>0$. On each umbilic constant-$\tau$ slice with $k\neq0$, the representative type fixes whether the trapping threshold $q$ for $|\hat\kappa|$ is below, equal to, or above 1. Whether or not this extends beyond the slices here to other slicings is open and may provide an even richer structure.

The role of the soliton vector also deserves comment. On the branch with $\xi \propto \partial_\varphi$ the soliton equation carries little beyond the Einstein condition (Section \ref{sec:class}). The CKY--RS structure carries more information precisely when the soliton vector has a non-vanishing $\partial_t$ component, which is the branch on which the flat representatives of \cite{Sherif2026} are recovered. This is a statement about the framework as much as about BTZ: the structure constrains the conformal factor through the background CKY geometry only when the soliton vector is not entirely aligned with the angular Killing field.

There are several open problems providing a rich pool of research directions. The rotating BTZ is the natural next step. There the CKY structure differs and the algebra argument does not directly carry over. Whether the classified family admits a CFT interpretation -- a ``unified'' holography in which a single factor captures flat, AdS, and dS representatives -- is not addressed here. The $q\lessgtr1$ criteria should be tested beyond the umbilic slices as well. Finally, the 3-dimensional argument which allows for the decoupling of non-closed KY forms from the soliton vector, relies on the Hodge duality between CKY 2-forms and conformal Killing vectors. In higher dimensions this Hodge duality is absent and therefore the classification of periodic solutions would have to be tackled differently. The 3-dimensional case is therefore special, and it is in this regime that the CKY--RS framework can be carried out quite neatly. 

%%%%%%%%%%%%%%%%%%%%

\begin{acknowledgments}
This research is supported by the Institute of Mathematics, funded through the High-level Talent Research Start-up Project Funding of the Henan Academy of Sciences (Project No. 251819085).
\end{acknowledgments}

%%%%%%%%%%%%%%%%%%%%

%%%%%%%%%%%%%%%%%%%%

\end{document}